\documentclass[11pt]{article}

\usepackage[letterpaper, margin=1in]{geometry}

\usepackage[parfill]{parskip}

\usepackage[utf8]{inputenc}

\usepackage{varioref}
\usepackage[linkcolor=black,colorlinks=true,citecolor=black,filecolor=black]{hyperref}
\usepackage{comment}

\usepackage{mathtools}
\usepackage{amsmath, amssymb, amsfonts, mathrsfs}
\usepackage[sc]{mathpazo} 
\usepackage{amsthm}
\usepackage{subcaption}
\usepackage[ruled, vlined]{algorithm2e}
\usepackage{aligned-overset}
\usepackage{cleveref}
\usepackage{authblk}
\usepackage{thmtools}
\usepackage{thm-restate}
\usepackage{nicefrac}
\usepackage[only,llbracket,rrbracket]{stmaryrd}
\usepackage{orcidlink}

\theoremstyle{plain}
\numberwithin{equation}{section}
\newtheorem{theorem}{Theorem}[section]

\newtheorem{lemma}[theorem]{Lemma}

\crefname{corollary}{Corollary}{Corollaries}
\crefname{lemma}{Lemma}{Lemmata}

\newcommand{\NP}{\ensuremath{\mathsf{NP}}\xspace}

\newcommand{\CoNP}{\ensuremath{\mathsf{CoNP}}\xspace}

\newcommand{\CLS}{\ensuremath{\mathsf{CLS}}\xspace}

\newcommand{\UEOPL}{\ensuremath{\mathsf{UEOPL}}\xspace}

\newcommand{\bbN}{\mathbb{N}}
\newcommand{\bbR}{\mathbb{R}}

\renewcommand{\epsilon}{\ensuremath\varepsilon}

\renewcommand{\phi}{\ensuremath{\varphi}}

\begin{document}
\author[1]{Sebastian Haslebacher\orcidlink{0000-0003-3988-3325}}
\author[2]{Hung P.\ Hoang\orcidlink{0000-0001-7883-4134}}
\author[3]{Mateusz Skomra\orcidlink{0000-0001-5650-5559}}
\affil[1]{Department of Computer Science, ETH Zurich, Switzerland}
\affil[2]{Algorithms and Complexity Group, Faculty of Informatics, TU Wien, Austria}
\affil[3]{Univ Toulouse, CNRS, LAAS-CNRS, Toulouse, France}
\title{Reducing ARRIVAL to P-Lin-Bellman and P-LCP}
\date{}
\maketitle

\begin{abstract}
    ARRIVAL is a reachability problem on a directed graph where a token moves deterministically by alternating between the two outgoing edges of each vertex on successive visits.
    We prove that ARRIVAL reduces to P-Lin-Bellman and consequently to the P-matrix Linear Complementarity Problem (P-LCP).
    This reveals a further parallel between ARRIVAL and simple stochastic games, which were also shown to be reducible to P-LCP in polynomial time by G\"{a}rtner and R\"{u}st (2005).
\end{abstract}

\renewcommand{\abstractname}{Acknowledgements}
\begin{abstract}
    Hung P. Hoang received funding from the Austrian Science Fund (FWF), project 10.55776/ ESP1136425.
    Mateusz Skomra received funding from the French National Research Agency (ANR), grant ANR-26-CE48-4720 (COSPA).
\end{abstract}

\section{Introduction}
\label{sec:introduction}

Consider a directed graph $G = (V, E)$ on $n$ vertices with two out-edges for each vertex: An \emph{even} out-edge and an \emph{odd} out-edge. Imagine that we put a token on a designated origin vertex $o \in V$ and let it walk on the edges of the graph according to the following rule: Whenever the token visits a vertex $v \in V$, $v$ sends the token along its even out-edge if $v$ has been visited an even number of times before, and it sends the token along its odd out-edge if it has been visited an odd number of times before. This means that $v$ will effectively alternate between sending the token along its even and odd out-edges, starting with the even one. Given a designated destination $d \in V$, ARRIVAL is the problem of deciding whether the token will ever visit $d$. 

ARRIVAL was first introduced in~\cite{DGKMW17}, where it was proven to lie in $\NP \cap \CoNP$. This made it unlikely that the problem is $\NP$-hard, but simultaneously the authors were not able to give any subexponential-time algorithms. Thus, in the following years, the problem's simplicity and lack of faster algorithms caught the attention of a small community of researchers~\cite{Kar17, GHHKMS18, fearnleyReachabilitySwitchingGames2021, GHH21, augerPolynomialTimeAlgorithm2022, websterStochasticArrivalProblem2022, hoangTwoCombinatorialReconfiguration2022, websterRecursiveArrivalProblem2023, Has25, ghorbaniQuasiPolynomialTimeAlgorithm2025, gartnerSinksLaddersARRIVAL2026, GLM26}. 

Besides the search for faster algorithms, considerable effort has been
devoted to understanding the structural complexity of ARRIVAL. 
In particular, it has been shown to belong to $\CLS$~\cite{GHHKMS18} and, subsequently, to its subclass $\UEOPL$~\cite{FGMS20}. 
Hoang~\cite{hoangTwoCombinatorialReconfiguration2022} shows the membership $\UEOPL$ also holds for the more general variant, G-ARRIVAL, where there are multiple tokens.
Moreover, the results of \cite{Has25} further imply a reduction from G-ARRIVAL to Piecewise-Linear Contraction, which also belongs to $\UEOPL$ \cite{FGMS20}. 

\paragraph{Our contributions.}
In this paper, we show a reduction from G-ARRIVAL to the P-matrix Linear Complementarity Problem (P-LCP). 
P-LCP and its generalization LCP are longstanding problems with a rich history, and we refer to the standard textbook~\cite{cottleLinearComplementarityProblem2009} for an overview. Our result reveals a further parallel between G-ARRIVAL and simple stochastic games, which can also be reduced to P-LCP~\cite{MR2194847} as well as Piecewise-Linear Contraction~\cite{EY10}.

To prove the reduction to P-LCP, we build on the work of~ \cite{borzechowskiTwoChoicesAre2024}, who introduced a problem called P-Lin-Bellman and proved that it is polynomial-time equivalent to P-LCP.
The underlying Lin-Bellman problem asks to find a solution of a system of non-linear equations involving maxima and minima of affine terms. 
At first sight, the fixed point equation from \cite{Has25} does not have such a formulation, as the underlying piecewise-linear functions can have exponentially many breakpoints. 
Nevertheless, it turns out that one can efficiently simulate the fixed point equation from \cite{Has25} using nested maximization and minimization. 
To do this, we use a variant of the construction of \cite{allamigeon2018_log_barrier} that was used to create a tropical central path with exponentially many breakpoints and also appeared in \cite{bezem2008exponential} in the study of mean payoff games. 
The remaining challenge is to establish that the resulting
Lin-Bellman system satisfies the promise of P-Lin-Bellman: it must admit a unique solution for every choice of its additive constants.
By exploiting the properties of the underlying
fixed-point formulation, we show that this is indeed the case.
This proves that our Lin-Bellman problem is in fact a P-Lin-Bellman problem and therefore it reduces to P-LCP.

\paragraph{Relation to recent work.}
In a recent preprint, Fan and Kim~\cite{fan2026polynomialtimealgorithmarrival} claim a polynomial-time algorithm for ARRIVAL.
Interestingly, their algorithm also builds on the contraction formulation of~\cite{Has25}, but exploits the structure of the underlying piecewise-linear functions in a different way.
While the existence of a polynomial-time reduction from ARRIVAL to P-LCP would follow immediately from their result, our construction shows a direct connection between ARRIVAL and P-LCP by an explicit encoding of the fixed-point equation of the discounted one-step update as a polynomial-size P-Lin-Bellman system.

\section{Preliminaries}
\label{sec:prelims}

\paragraph{Switch Graph} The notion \emph{switch graph} is used to refer to the underlying directed graph of a G-ARRIVAL instance, and this terminology dates back to~\cite{DGKMW17}. Formally, a switch graph is a tuple $G = (V, E, s_0, s_1)$ with $s_0, s_1 : V \rightarrow V$ and $E = \{(v, s_0(v)) \mid v \in V\} \cup \{(v, s_1(v)) \mid v \in V\}$. 

\paragraph{G-ARRIVAL} An instance of G-ARRIVAL consists of a switch graph along with a set of terminals $T \subseteq V$. Moreover, we are given a number $t^+_v \in \bbN_0$ of starting tokens for each terminal $v \in T$. We use $t^+ = \sum_{v \in T} t^+_v$ for the total number of starting tokens and assume $t^+ \geq 1$. The problem of G-ARRIVAL consists of predicting the end-state of a non-deterministic procedure that moves the tokens along the edges of the graph. The procedure starts by moving $\lceil \frac{t^+_v}{2} \rceil$ tokens from $v$ to $s_0(v)$ and $\lfloor \frac{t^+_v}{2} \rfloor$ tokens from $v$ to $s_1(v)$, simultaneously for every terminal $v \in T$. Then, as long as there is a token on a non-terminal vertex $v \in V \setminus T$, choose one such token non-deterministically and move it along the out-edge of $v$ that was used fewer times so far. In case of a tie, use the even out-edge. The procedure stops once all tokens have reached a terminal again. One can prove that the number of tokens $t^-_v$ arriving at terminal $v \in T$ is independent of the non-deterministic choices (this follows from~\cite{DGKMW17}, see also~\cite{GHH21} and~\cite{hoangTwoCombinatorialReconfiguration2022}, or~\cite{Has25}), and G-ARRIVAL is the problem of computing $t^-_v$ for all $v \in T$.

\paragraph{One-Step Update} It was proven in~\cite{Has25} that G-ARRIVAL reduces to solving a system of equations that they call the one-step update. In order to define it, we first need to introduce the two step functions $h_0, h_1 : \bbR \rightarrow \bbR$ defined as 
\[
    h_0(x) = \min(x - \lfloor \frac{x}{2} \rfloor, \lceil \frac{x}{2} \rceil) \quad \text{ and } \quad h_1(x) = \max(\lfloor \frac{x}{2} \rfloor, x - \lceil \frac{x}{2} \rceil)
\]
for $x \in \bbR$. Observe that $h_0$ and $h_1$ are both continuous and monotone functions.  Moreover, we have $h_0(x) + h_1(x) = x$ and $h_1(x) \leq h_0(x) \leq h_1(x) + 1$ for all $x \in \bbR$.

Consider now a switch graph $G = (V, E, s_0, s_1)$. The one-step update of this switch graph is a function $f : \bbR_{\geq 0}^{V} \rightarrow \bbR_{\geq 0}^{V}$ defined by
\[
    f_v(x) = \sum_{u \in V : s_0(u) = v} h_0(x_u) + \sum_{u \in V : s_1(u) = v} h_1(x_u)
\]
for all $v \in V$. It turns out that this one-step update is monotone and nonexpansive (in the $\ell_1$-metric).
Here, monotonicity means $f(x) \leq f(y)$ whenever $x \leq y$, where the comparisons are coordinate-wise.
Note that the one-step update has a trivial fixed point at $x_v = 0$ for all $v \in V$. 

Things become more interesting once we incorporate a set of terminals $T \subseteq V$ and the starting tokens $(t^+_v)_{v \in T}$: In particular, the projected one-step update $g : \bbR_{\geq 0}^{V \setminus T} \rightarrow \bbR_{\geq 0}^{V \setminus T}$ is obtained from the one-step update $f$ by setting $x_v = t^+_v$ for all $v \in T$ (hence, these are now constants). The projected one-step update is still monotone and $\ell_1$-nonexpansive, and it turns out that any non-negative integral fixed point $x = g(x)$ of $g$ is enough to solve the associated G-ARRIVAL instance~\cite{Has25}. 

We can make this projected one-step update a contraction map by multiplying with an artificial contracting factor: For $\gamma \in (0, 1)$, we call $g^{(\gamma)} = (1 - \gamma) g$ the $(1 - \gamma)$-discounted projected one-step update, which is $(1 - \gamma)$-contracting (in the $\ell_1$-metric) and thus has a unique fixed point. For $\gamma \in (0, \frac{1}{t^+(1 + n2^n)})$ with $n = |V|$, finding the unique fixed point $x^*$ of this contraction is enough to solve G-ARRIVAL~\cite{Has25}. Moreover, it is guaranteed that the unique fixed point $x^*$ satisfies $\|x^*\|_1 \leq n2^nt^+$~\cite{Has25}.

\paragraph{Lin-Bellman system.}
A Lin-Bellman system consists of $n$ variables $(x_1, \dots, x_n) = x$ that are grouped into two sets $S_{\max} \sqcup S_{\min} = [n]$. For each $i \in S_{\max}$, the system has one equation of the form
\[
    x_i = \max( \ell^{(i)} \cdot x + q_i, r^{(i)} \cdot x),
\]
and for each $i \in S_{\min}$ it has an equation of the form 
\[
    x_i = \min( \ell^{(i)} \cdot x + q_i, r^{(i)} \cdot x).
\]
The vectors $\ell^{(i)}, r^{(i)} \in \bbR^n$ and the scalars $q_i \in \bbR$ are given for every $i \in [n]$, and the $\cdot$ denotes the standard scalar product of two vectors. Such a Lin-Bellman system is considered a P-Lin-Bellman system if and only if it has a unique solution for every choice of $q \in \bbR^n$. 
The problem has been shown to be polynomial-time equivalent to P-LCP~\cite{borzechowskiTwoChoicesAre2024}.

\section{Reducing ARRIVAL to P-Lin-Bellman and P-LCP}
\label{sec:reduction}

In this section, we describe the reduction from G-ARRIVAL to P-Lin-Bellman. 
On a high level, we achieve this as follows: We know from \Cref{sec:prelims} that G-ARRIVAL reduces to finding the fixed point of the discounted one-step update. In \Cref{sec:simulating_step_functions}, we will describe a ``Lin-Bellman gadget'' that simulates the step functions $h_0$ and $h_1$ that are used in the discounted one-step update. By replacing the occurences of $h_0$ and $h_1$ with this gadget, we then obtain a Lin-Bellman system that simulates the discounted one-step update. The simulation works correctly for a specific choice of $q$. But we prove that for any choice of $q$, the Lin-Bellman system is still contracting in the $\ell_1$-metric, which means that it must have a unique solution. Thus, we conclude that it is in fact a P-Lin-Bellman system.

\subsection{Simulating Step Functions}
\label{sec:simulating_step_functions}

Recall the step functions $h_0, h_1$ that are used in the one-step update for G-ARRIVAL. In this section, we will show how they can be simulated with a system of min/max equations in the style of Lin-Bellman. For this, let $x \in \bbR$ be our input variable and consider new scalar variables $y_1, y_2, \dots, y_{2k}$ and weight parameters $w_1, w_2, \dots, w_{k},$ $\tilde{w}_1, \tilde{w}_2, \dots, \tilde{w}_{k}$.  We introduce the equations 
\[
    y_1 = \min\{x + w_1, 0\}, \qquad y_2 = \max\{-w_1,x\} + \min\{\tilde{w}_1,0\},
\]
and for all $i \in [k] \setminus \{1\}$,
    \begin{align*}
        y_{2i-1} &= \min\{y_{2i-3} + w_i, y_{2i-2}\} \\
        y_{2i} &= \max\{ y_{2i-2} - w_i, y_{2i-3}\} + \max\{\tilde{w}_i,0\}.
    \end{align*}

Observe that the dependencies in the above system of equations form a directed acyclic graph with source $x$. Thus, for any choice of $x$ and any fixed weights, there is a unique solution to the system of equations, and we can therefore define the two functions $M^k, m^k : \bbR \rightarrow \bbR$ that map $x$ to $y_{2k}$ and $y_{2k - 1}$, respectively.
Independently of the chosen weights, these functions satisfy the following important properties.

\begin{lemma}[Gadget Properties]
\label{lemma:gadget_properties}
    For any $k \in \bbN$ and for any choice of the weight parameters $w_1, w_2, \dots, w_{k}$, $\tilde{w}_1, \tilde{w}_2, \dots, \tilde{w}_{k}$, 
    the functions $M^k$ and $m^k$ satisfy the following properties:
    \begin{itemize}
        \item They satisfy $M^k(x) + m^k(x) = x + \min\{\tilde{w}_1,0\} + \sum^k_{i=2} \max\{\tilde{w}_i,0\}$, for all $x$.
        \item They are monotone, i.e.\ for all $x \leq z$ we have $M^k(x) \leq M^k(z)$ and $m^k(x) \leq m^k(z)$, respectively. 
        \item They satisfy $|M^k(x) - M^k(z)| + |m^k(x) - m^k(z)| = |x - z|$,  for all $x, z$.
    \end{itemize}
\end{lemma}
\begin{proof}
    From the definition of $y_{i}$ for $i \in [2k]$, we obtain
    \begin{align*}
        y_{2i-1} + y_{2i} & = x + \min\{\tilde{w}_1,0\} & \text{when $i = 1$,}\\
        y_{2i-1} + y_{2i} & = y_{2i-3} + y_{2i-2} + \max\{\tilde{w}_i,0\} & \text{when $i > 1$.}
    \end{align*}    
    Summing the expressions above for all $i$, we obtain the first property of the lemma statement.

    Next, we prove the second property by induction.
    For the base case, $m^1(x) = \min\{x + w_1, 0\}$ and 
        $M^1(x) = \max\{-w_1,x\} + \min\{\tilde{w}_1,0\}$.
    Since all terms are monotone, $M^1(x)$ is also monotone.

    For the inductive step, by construction, we have
    \begin{align*}
        m^k(x) &= \min\{m^{k-1}(x) + w_k, M^{k-1}(x)\}, \\
        M^k(x) &= \max\{ M^{k-1}(x) - w_k, m^{k-1}(x) \} + \max\{\tilde{w}_i,0\}.
    \end{align*}
    Again, all terms are monotone by the inductive hypothesis.
    Hence, $m^k(x)$ and $M^k(x)$ are also monotone.

    Finally, for $x \leq z$, applying the first two properties, we obtain 
    \begin{align*}
        |M^k(z) - M^k(x)| + |m^k(z) - m^k(x)| &=  
        M^k(z) - M^k(x) + m^k(z) - m^k(x) \\
        &= \left( M^k(z) + m^k(z) \right) - \left( M^k(x) + m^k(x) \right) \\
        &= z - x.
    \end{align*}
    The last property then follows. \qedhere
\end{proof}

By choosing the weights correctly, we can simulate the step functions $h_0(x)$ and $h_1(x)$ from the one-step update with $M^k(x)$ and $m^k(x)$, respectively. This simulation is restricted to the interval $[0, 2^{k} - 1]$, which crucially is exponentially large in the number of variables in the gadget (which is proportional to $k$).

\begin{lemma}[Simulating Step Functions]
\label{lemma:simulating}
    Let $k \in \bbN$ with $k \geq 2$ be arbitrary. By choosing the weights $w_1 = \tilde{w}_1 = - 2^{k - 1} + 1$ and $w_{i} = \tilde{w}_i = 2^{k - i}$ for all $i \in \{2, \dots, k\}$ in the above construction, we have $h_0(x) = M^k(x)$ and $h_1(x) = m^k(x)$ for all $x \in [0, 2^{k} - 1]$.
\end{lemma}
\begin{proof}
    Observe first that we have $M^k(x) + m^k(x) = x + \sum_{i = 1}^k \tilde{w}_i = x$ by \Cref{lemma:gadget_properties} and our choice of weights. Consider now the values of the variables $y_1, \dots, y_{2k}$ of the gadget, and recall that we defined $M^k(x)$ to be the value of $y_{2k}$ and $m^k(x)$ to be the value of $y_{2k - 1}$. 
    
    We will prove inductively that we have $0 \leq y_{2i} - y_{2i - 1} \leq 2^{k - i}$ for all $i \in [k]$ and all $x \in [0, 2^{k} - 1]$. 
    Indeed, for $i = 1$, we have 
    \begin{align*}
        y_2 - y_1 &= \max\{-w_1,x\} + \min\{\tilde{w}_1,0\} - \min\{x + w_1, 0\} \\
        & = \max\{-w_1, x\}  + w_1 + \max\{-x-w_1,0\} \\
        & = \max\{0, x + w_1\} + \max\{-x-w_1,0\} \\
        & = |x + w_1| \in [0, 2^{k-1}],
    \end{align*}
    where the second equation follows from the fact that $\tilde{w}_1 = w_1 = -2^{k-1} + 1$, and the last inclusion in the range additionally follows from the fact that $x \in [0, 2^k-1]$.
    For the inductive step, consider $i \geq 2$ and assume the statement is true for $i - 1$. 
    Then, from the definition, we obtain
    \begin{align*}
        y_{2i} - y_{2i-1} &= \max\{ y_{2i-2} - w_i, y_{2i-3}\} + \max\{\tilde{w}_i,0\} - \min\{y_{2i-3} + w_i, y_{2i-2}\} \\
        &= \max\{ y_{2i-2} - w_i, y_{2i-3}\} + w_i + \max\{-y_{2i-3} - w_i, -y_{2i-2}\} \\
        &= \max\{ y_{2i-2} - y_{2i-3} - w_i, 0\} + \max\{0, -y_{2i-2} + y_{2i-3} + w_i\} \\
        &= |y_{2i-2} - y_{2i-3} - w_i| \in [0, 2^{k-i}],
    \end{align*}
    where the second equation follows from the fact that $\tilde{w}_i = w_i = 2^{k-i}$, the last inclusion in the range additionally follows from the inductive hypothesis that $y_{2i-2} - y_{2i-3} \in [0, 2^{k-i+1}]$, and the third equation is obtained by subtracting $y_{2i-3}$ to both terms of the first maximum and adding $w_i + y_{2i-3}$ to the second maximum.
     
     In particular, we have established $0 \leq M^k(x) - m^k(x) \leq 2^{k - k} = 1$. 
     Combined with the integrality of our weights and the observation that $M^k(x) + m^k(x) = x$ above, this implies that $M^k(t) = \lceil t/2 \rceil$ and $m^k(t) = \lfloor t/2 \rfloor$ for integral values $t \in [0, 2^k-1]$.
     In particular, if $t$ is even, then we have $m^k(t) = m^k(t+1)$.
     Then since $m^k$ is monotone (by \Cref{lemma:gadget_properties}), we have $m^k(x) = \lfloor x/2 \rfloor$ for all $x \in [t, t+1]$.
     Since $M^k(x) + m^k(x) = x$, we then obtain $M^k(x) = \lceil x/2 \rceil$ for all $x \in [t, t+1]$.
     By an analogous argument, if $t$ is odd and in the range $[1, 2^k-3]$, we also obtain $M^k(x) = \lceil x/2 \rceil$ and then $m^k(x) = \lfloor x/2 \rfloor$ for all $x \in [t,t+1]$.
     The lemma then follows.
\end{proof}

\subsection{From One-Step Update to Lin-Bellman}

Consider now the discounted one-step update $g^{(\lambda)} : \bbR_{\geq 0}^{V \setminus T} \rightarrow \bbR_{\geq 0}^{V \setminus T}$ with
\[
    g^{(\lambda)}_v(x) = \lambda \left( \sum_{u \in V \setminus T : s_0(u) = v} h_0(x_u) + \sum_{u \in T : s_0(u) = v} h_0(t^+_u) + \sum_{u \in V \setminus T : s_1(u) = v} h_1(x_u) + \sum_{u \in T : s_1(u) = v} h_1(t^+_u) \right)
\]
for all $v \in V \setminus T$, associated with an instance of G-ARRIVAL consisting of a switch graph $G = (V, E, s_0, s_1)$ with terminals $T$ and token numbers $(t^+_v)_{v \in V}$. Observe that the terms $h_0(t^+_u)$ and $h_1(t^+_u)$ are constants for every $u \in T$. Concretely, observe that with 
\[
    q_v := \lambda \left(  \sum_{u \in T : s_0(u) = v} h_0(t^+_u) + \sum_{u \in T : s_1(u) = v} h_1(t^+_u) \right) \geq 0
\]
for $v \in V \setminus T$, the search for a fixed point of $g^{(\lambda)}$ is equivalent to finding a solution to the system of equations 
\[
    x_v = \sum_{u \in V \setminus T : s_0(u) = v} \lambda h_0(x_u)+ \sum_{u \in V \setminus T : s_1(u) = v} \lambda h_1(x_u) + q_v \quad \quad \forall v \in V \setminus T,
\]
which can be rewritten as 
\[
    x_v = \max\left( \sum_{u \in V \setminus T : s_0(u) = v} \lambda h_0(x_u)+ \sum_{u \in V \setminus T : s_1(u) = v} \lambda h_1(x_u) + q_v, 0\right)  \quad \quad \forall v \in V \setminus T, 
\]
assuming $x \in \bbR^{V \setminus T}_{\geq 0}$. Finally, we replace the occurrences of $h_0(x_u)$ and $h_1(x_u)$ for $u \in V \setminus T$ with the gadget from \Cref{sec:simulating_step_functions}. Concretely, we obtain the equations 
\[
    x_v = \max\left( \sum_{u \in V \setminus T : s_0(u) = v} \lambda M^k(x_u)+ \sum_{u \in V \setminus T : s_1(u) = v} \lambda m^k(x_u) + q_v, 0\right)  \quad \quad \forall v \in V \setminus T, 
\]
where $k$ remains to be chosen. Note that we use an independent instantiation of the gadget for each $u \in V \setminus T$. In particular, this means that we add $2k$ additional variables and equations for each $u \in V \setminus T$. As shown in \Cref{sec:simulating_step_functions}, these additional equations already are in the form required by Lin-Bellman. 

More explicitly, we consider the following Lin-Bellman system. Fix $k \ge 2$. For each vertex $u \in V \setminus T$ we fix weights $w^u_1, \dots, w^u_k$ and $\tilde{w}^u_1, \dots, \tilde{w}^u_k$. We also introduce variables $y^u_1, \dots, y^u_{2k}$. The Lin-Bellman system is then given by the following set of equations in variables $(x_u,y^u_i)$ for all $u \in V \setminus T$:
\begin{equation}\label{eq:Lin-Bellman}
\begin{aligned}
\quad y^u_1 &= \min(x_u + w^u_1, 0), \\
\quad y^u_2 &= \min(x_u - y^u_1 + \widetilde{w}^u_1, x_u - y^u_1), \\
 \ \forall i \in \{3,\dots,2k\}, \quad y^u_i &= \begin{cases} \max\{ y^u_{i-3} + y^u_{i-2} - y^u_{i-1} + \widetilde{w}^u_{i/2}, y^u_{i-3} + y^u_{i-2} - y^u_{i-1} \} &\text{if $i$ is even,}\\
    \min\{y^u_{i - 2} + w^u_{(i + 1)/2}, y^u_{i - 1}  \} &\text{if $i$ is odd,}
    \end{cases}\\
 \quad x_v &= \max\left( \sum_{u \in V \setminus T : s_0(u) = v} \lambda y^u_{2k} + \sum_{u \in V \setminus T : s_1(u) = v} \lambda y^u_{2k-1} + q_v, 0\right).  \quad \quad  
\end{aligned}
\end{equation}

Having completed the construction, it is left to prove its correctness. We first prove that the constructed Lin-Bellman system has the desired solution if $k$ and the weights of the gadgets are chosen appropriately. 

\begin{lemma}[Simulating One-Step Update]
\label{lemma:simulating one-step update}
    For $k \geq n + \log n + \log t^+ + 1$ and weights chosen as in \Cref{lemma:simulating} in each gadget, the unique fixed point of the discounted one-step update can be extended to a solution of the above Lin-Bellman system.
\end{lemma}
\begin{proof}
    Let $x^\star \in \bbR_{\geq 0}^{V \setminus T}$ be the unique fixed point of the discounted one-step update. Recall from \Cref{sec:prelims} that we have $\|x^\star\|_1 \leq n2^n t^+$ and in particular $x^\star_u \in [0, n2^n t^+]$ for all $u \in V \setminus T$. By \Cref{lemma:simulating}, we thus observe that with our choice of $k$, we have $M^k(x^\star_u) = h_0(x^\star_u)$ and $m^k(x^\star_u) = h_1(x^\star_u)$. In other words, our choice of $k$ guarantees that $M^k$ and $m^k$ exactly simulate $h_0$ and $h_1$ for the values of $x^\star$, and thus we can extend $x^\star$ to a solution of the above Lin-Bellman system by solving the gadgets. 
\end{proof}

Next, we prove that independently of the choice of $k$, the chosen weights in the gadgets, and the values of $q_v$ for $v \in V \setminus T$, the constructed Lin-Bellman system has a unique solution. 

\begin{lemma}[Uniqueness]
\label{lemma:uniqueness}
    The constructed Lin-Bellman system has a unique solution for any choice of $k$, the weights in the gadgets, and any choice of $q \in \bbR^{V \setminus T}$. 
\end{lemma}
\begin{proof}
    Fix arbitrary weights $(w^u_i, \widetilde{w}^u_i, q_v)$.
    Given $x \in \bbR^{V \setminus T}$, the values of $y^u_{2k} = M^{k,u}(x_u)$ and $y^u_{2k-1} = m^{k,u}(x_u)$ are uniquely determined by the equations of the Lin-Bellman system that encode the gadgets. In other words, we can treat $M^{k,u}(x_u)$ and $m^{k,u}(x_u)$ as functions of $x_u$ for any $k$ and the chosen weights. We will thus proceed to show that the function $f : \bbR^{V \setminus T} \rightarrow \bbR^{V \setminus T}$ defined by
    \[
        f_v(x) := \max\left( \sum_{u \in V \setminus T : s_0(u) = v} \lambda M^{k,u}(x_u)+ \sum_{u \in V \setminus T : s_1(u) = v} \lambda m^{k,u}(x_u) + q_v, 0\right) 
    \]
    for all $v \in V \setminus T$ and $x \in \bbR^{V \setminus T}$ is $\lambda$-contracting. In other words, assuming the equations in all gadgets are fulfilled, the resulting induced function on the ``original variables'' is $\lambda$-contracting, which immediately implies existence of a unique solution. However, before showing this, we observe that we can restrict ourselves to the non-negative orthant $\bbR_{\geq 0}^{V \setminus T}$: Indeed, $f$ cannot have a fixed point outside of this non-negative orthant, by its definition. Thus, let now $x, y \in \bbR_{\geq 0}^{V \setminus T}$ be arbitrary.
    Observe that we can get rid of the max-expression and write
    \[
        |f_v(x) - f_v(y)| \leq \lambda \left| \sum_{u \in V \setminus T : s_0(u) = v}  (M^{k,u}(x_u) - M^{k,u}(y_u)) + \sum_{u \in V \setminus T : s_1(u) = v}  (m^{k,u}(x_u) - m^{k,u}(y_u)) \right|
    \]
    for all $v \in V \setminus T$. Since every vertex $u \in V \setminus T$ has exactly one even out-neighbor $s_0(u)$ and one odd out-neighbor $s_1(u)$, we get 
    \begin{align*}
        \|f(x) - f(y)\|_1 &= \sum_{v \in V \setminus T} |f_v(x) - f_v(y)| \\
         &\leq \lambda \sum_{v \in V \setminus T} \left| \sum_{u \in V \setminus T : s_0(u) = v}  (M^{k,u}(x_u) - M^{k,u}(y_u)) + \sum_{u \in V \setminus T : s_1(u) = v}  (m^{k,u}(x_u) - m^{k,u}(y_u)) \right| \\
        &\leq \lambda \sum_{u \in V \setminus T} \left( | M^{k,u}(x_u) - M^{k,u}(y_u) | + | m^{k,u}(x_u) - m^{k,u}(y_u) | \right)  \\
        &\leq \lambda \|x - y\|_1, 
    \end{align*}
    where we have used \Cref{lemma:gadget_properties}, which holds for arbitrary choices of the weights, in the last step. We conclude that $f$ is indeed $\lambda$-contracting in the $\ell_1$-metric, which implies that it indeed has a unique fixed point. This fixed point can be extended in a unique way to a solution of the Lin-Bellman system. Conversely, any solution to the Lin-Bellman system gives a fixed point of $f$ by restricting it to the variables $(x_v)$. Hence, the Lin-Bellman system has a unique solution.
\end{proof}

Together, the two lemmata above allow us to conclude the reduction. 
\begin{theorem}[Reduction]
\label{thm:reduction}
    There is a polynomial-time reduction from G-ARRIVAL to P-Lin-Bellman. 
\end{theorem}
\begin{proof}
    Clearly, the construction shown in this section can be implemented in polynomial time. \Cref{lemma:uniqueness} guarantees that the resulting Lin-Bellman system is in fact P-Lin-Bellman. In particular, when choosing $k$ as well as the weights in the gadgets and the vector $q \in \bbR^{V \setminus T}$ appropriately, the system must have a unique solution which corresponds to the unique fixed point of the discounted one-step update by \Cref{lemma:simulating one-step update}. Hence, solving the P-Lin-Bellman system also allows us to efficiently deduce the unique fixed point of the discounted one-step update and hence the solution to G-ARRIVAL. 
\end{proof}

\bibliographystyle{alphaurl}
\bibliography{refs}

\end{document}